\documentclass[useAMS,usenatbib]{aa}  

\usepackage{graphicx}
\usepackage{txfonts}
\usepackage{graphicx} 
\usepackage{times}
\usepackage{epstopdf}
\usepackage{amsfonts}
\usepackage{amsmath}
\usepackage{amsbsy}
\usepackage{bm}
\usepackage{url}
\usepackage{microtype}
\usepackage{rotating}
\usepackage{sidecap}
\usepackage{longtable}
\usepackage{lscape}
\usepackage{rotating}
 \usepackage{array,multirow,graphicx}
\usepackage[export]{adjustbox}
\usepackage{amssymb,xcolor}
\usepackage{colortbl}
\usepackage{booktabs}
\usepackage{multirow}
\usepackage{url}
\usepackage{longtable}
\usepackage{arydshln}
\usepackage[table]{xcolor}
\usepackage{diagbox}
\usepackage[utf8]{inputenc}
\usepackage[switch]{lineno}

\def\apjs{ApJ}

\def\aap{A\&A}
\def\apjl{ApJ}

\newcommand\T{\rule{0pt}{2.6ex}}       
\newcommand\B{\rule[-1.2ex]{0pt}{0pt}}

\usepackage{hyperref}

\hypersetup{
			colorlinks=true,
			linkcolor=blue,
            linktoc=page,
			anchorcolor=black,
			citecolor=blue,
			urlcolor=blue,
 }
\begin{document} 


   \title{The atypical radio-bright outburst of 4U\,1630-47 as seen by MeerKAT}

 \titlerunning{4U\,1630-47 2025 outburst}
   \author{I. Mariani
          \inst{1}\inst{,2}
          \and
          S.E. Motta
          \inst{1}\inst{,3}
          \and
          M. Del Santo\inst{4}
          \and
          C. Miceli\inst{5}
          \and
          R. Fender\inst{3}\inst{,6}
          \and
          A. Segreto\inst{4}
          \and
          F. Carotenuto\inst{7}
          \and
          A. Marino\inst{8}\inst{, 9}\inst{, 10}\inst{, 11}\inst{, 5}
          \and
          F. J. Cowie\inst{3}
          \and
          C. Salvaggio\inst{1}
          \and
          M.C. Baglio\inst{1}
          \and
          J. Crook-Mansour\inst{3}
          \and
          Z. Zhang\inst{3}
          }

    \authorrunning{I. Mariani et al. }

   \institute{Istituto Nazionale di Astrofisica, Osservatorio Astronomico di Brera, via E.\,Bianchi 46, 23807 Merate (LC), Italy\\
              \email{isabella.mariani@inaf.it}
        \and
            Università degli Studi di Milano Bicocca, Dipartimento di Fisica, Piazza dell'Ateneo Nuovo, 1 - 20126, Milano Casella, Italy
        \and
            University of Oxford, Department of Physics, Astrophysics, Denys Wilkinson Building, Keble Road, OX1 3RH Oxford, United Kingdom
        \and
        Istituto Nazionale di Astrofisica, IASF Palermo, via Ugo La Malfa 153, 90146 Palermo, Italy 
        \and
        Universitat Politècnica de Catalunya, Departament de Física, EEBE , Av. Eduard Maristany 16, 08019, Barcelona, Spain
        \and
        Department of Astronomy, University of Cape Town, Private Bag X3, 7701 Rondebosch, South Africa
        \and
        Istituto Nazionale di Astrofisica, Osservatorio Astronomico di Roma, via Frascati 33, 00078 Monte Porzio Catone (RM), Italy
        \and
        Departamento de Física, Universidad de Santiago de Chile (USACH), Av. Víctor Jara 3493, Estación Central, Chile
        \and 
        Center for Interdisciplinary Research in Astrophysics and Space Sciences (CIRAS), Universidad de Santiago de Chile.
        \and 
        Institute of Space Sciences (ICE, CSIC), Campus UAB, Carrer de Can Magrans s/n, E-08193 Barcelona, Spain
        \and
        Institut d’Estudis Espacials de Catalunya (IEEC), 08860 Castelldefels (Barcelona), Spain
        }

   \date{Received 4 June 2026 / accepted 29 November 2026}

 
\abstract
{X-ray binaries (XRBs) emit radiation through the accretion of matter from a companion star onto a compact object, a process that can also drive the formation of fast, collimated outflows, called jets. Most black hole XRBs are transient systems, producing steady compact jets during quiescence and hard X-ray states, and discrete ejecta during transitions to softer states. Quasi-simultaneous X-ray and radio observations reveal a strong coupling between accretion and jet ejection throughout the outburst evolution.}
{In this paper, we investigate the 2025 outburst of the black hole candidate XRB 4U\,1630-47, which exhibited unusually bright radio emission compared to previous events. We aim to assess how this outburst deviates from typical behaviour and explore the implications of such strong radio emission.} 
{We used radio and X-ray observations obtained with the MeerKAT interferometer and the Swift satellite, respectively, spanning the period from April 7th to July 27th, 2025. We also included MAXI X-ray monitoring data from the four most recent outbursts. We identified transitions between accretion states by constructing hardness–intensity diagrams (HID) and compared the evolution of different outbursts in the radio:X-ray luminosity plane. }
{We find that the exceptionally bright radio emission from 4U\,1630-47 is accompanied by strong spectral index variability in radio. Compact jet emission is detected at the beginning and end of the outburst, with possible quenching during softer X-ray states. Extremely low spectral index values observed during the return to quiescence may  indicate particle re-acceleration from jet–environment interaction. The HID and X-ray spectral analysis indicate that the 2025 outburst remained spectrally harder with respect to previous outbursts. Differently from the past, 4U\,1630-47 exhibits a shallower $L_{\text{radio}}$ vs. $L_X$ relation.}
{We conclude that the coupled radio:X-ray evolution identifies the 2025 outburst as a peculiar event. The lack of a clear transition to a canonical soft state and unusually bright radio emission tentatively support a failed-outburst interpretation.}

            
   \maketitle
%


\section{Introduction}
X-ray binaries (XRBs) are binary systems where a compact object such as a black hole (BH) or a neutron star accretes matter from a companion star. The process of accretion often leads to the formation of fast, collimated outflows, called jets. Jets are observed in accreting systems across a wide range of mass scales. Other than XRBs, they are observed in active galactic nuclei, tidal disruption events, gamma ray bursts and young stellar objects.

Most BH-XRBs are transient systems: they spend the majority of their lifetime in a low-luminosity quiescent state (below $10^{32}$ erg s$^{-1}$). Periodically they go into outburst, where their multi-wavelength emission rises by order of magnitudes with respect to the quiescent phase. The outburst evolution is tracked by the succession of different accretion states, defined by diverse luminosities and spectral and timing properties in the X-rays (see \citealt{Belloni2016} for a review). BH-XRBs leave the quiescent state to enter the hard state at low luminosity, in which the X-ray emission is mainly coming from disc photons being scattered by a region close to the BH, called corona (\citealt{Thorne1975}, \citealt{Done2007}). During this phase, the spectrum is dominated by a non-thermal Comptonised component that peaks in the hard X-rays. Afterwards, the luminosity increases as the X-ray spectrum starts to soften, i.e., the multicolour disc blackbody component, coming from the optically thick -- geometrically thin accretion disc \citep{Shakura1973}, emerges. The thermal component gradually becomes stronger during the intermediate state and dominates the spectrum when the source reaches the soft state (peaking around 1 keV). The source then re-enters the intermediate state as the Comptonised component becomes gradually dominant again; the outburst ends with the system returning to the hard state and subsequently to quiescence.

This evolution is well traced in the Hardness-Intensity-Diagram (HID), where the X-ray flux is plotted against the X-ray hardness. During ordinary outburst, sources move from the right side of the diagram (hard branch) to the left one (soft branch), and then counterclockwise as they return to quiescence, forming a q-shape. 
\textit{Ordinary} outbursts differ from \textit{failed} and \textit{hard-only} outbursts (e.g., \citealt{Delsanto16}, \citealt{Bassi19}, \citealt{Motta_2021_integral})\footnote{The reader should note that we adopt this nomenclature to clearly distinguish between \textit{failed} and \textit{hard-only} outbursts, consistently with the choice of \cite{Motta_2021_integral}. In the literature, both failed and hard-only outbursts are often referred to as \textit{failed-transition} outbursts, which may lead to ambiguity between the two classes.}. 
In failed outbursts, a BH-XRB never reaches a steady soft state, but only a hard-intermediate state (meaning that the disc component is present in the X-ray spectrum, but the non-thermal component is still important in the spectrum); afterwards, the source spectrum hardens again returning to quiescence. In hard-only outbursts, the transition to the intermediate state does not occur and the source remains in the hard state throughout the event, only increasing/decreasing in flux. In the HID, failed outbursts trace a hysteresis path (q-shape) that is less pronounced than in ordinary outbursts (e.g., J1753.5-0127, H1743-322, see \citealt{Soleri_2013}, and \citealt{Motta2010a}, respectively), unlike hard-only outbursts \citep{Alabarta_2021}, which only trace vertical tracks in the hard state. Failed and hard-only outbursts have been observed either as stand-alone events (e.g., in H1743-322, \citealt{Capitanio2009}, \citealt{Motta2010a}), or after a main, ordinary outburst (e.g., in MAXI\,J1820+070, \citealt{Bright_2025}).

The jet emission, seen primarily in the radio band and up to the near-infrared/optical band, evolves following the different X-ray states (see e.g., \citealt{Fender2004}, \citealt{Fender2009}, \citealt{Fender2010a}). During the hard state, a continuously accelerated and highly collimated jet is launched, called the compact jet. The compact jet shows a flat/slightly inverted spectrum over the radio band, consistent with self-absorbed synchrotron emission \citep{Blandford1979}. At higher frequencies, typically in the infrared regime, the jet emission becomes optically thin, leading to a steepening of the spectrum and producing a characteristic spectral break \citep{Russel_2013a}. In this phase, the X-ray and radio luminosity exhibit a strong, positive correlation (\citealt{Gallo2003}, \citealt{Gallo2018}). This correlation maps two roughly separated populations of BH XRBs: the \textit{standard track} sources ($L_{\text{radio}} \propto L_X^{0.6}$ \citealt{Corbel2013}), and the \textit{steep track} sources ($L_{\text{radio}} \propto L_X$, \citealt{Gallo2012}). The differences between the two populations may be connected with the inclination angle of the system \citep{Motta_2018}, the radio spectral index \citep{EspinasseFender_2018}, the X-ray rms variability (\citealt{Dincer_2014}, \citealt{Motta_2018}) or with the radiative eﬃciency of the accretion flow \citep{Coriat2011}. Nevertheless, a handful of sources have been observed to switch between the different tracks during the evolution of the outburst, and they are referred to as \textit{hybrid} sources (see e.g., \citealt{Coriat2011}, \citealt{Motta_2018}, \citealt{Carotenuto_2021b}, \citealt{Hughes_2025b}). 
Compact jets are quenched during the soft state (e.g., \citealt{Fender1999}, \citealt{Russell2011a}, \citealt{Bright2020}), while during the hard-to-soft state transitions radio flares are detected \citep{Tetarenko_2017}, and are thought to be associated with the launch of mildly relativistic ejecta (e.g., \citealt{Mirabel1994}, \citealt{Corbel2002}, \citealt{Miller-Jones2019}), exhibiting optically thin synchrotron emission \citep{Fender2019}. This results from the jet spectral break shifting to lower frequencies during flaring events, causing the radio spectrum to evolve gradually from optically thick to optically thin synchrotron emission. This evolution is qualitatively consistent with adiabatic expansion from a synchrotron-emitting plasma bubble \citep{vanderLaan1966}.

\begin{figure*}[ht!]
    \centering
    \includegraphics[width=\linewidth]{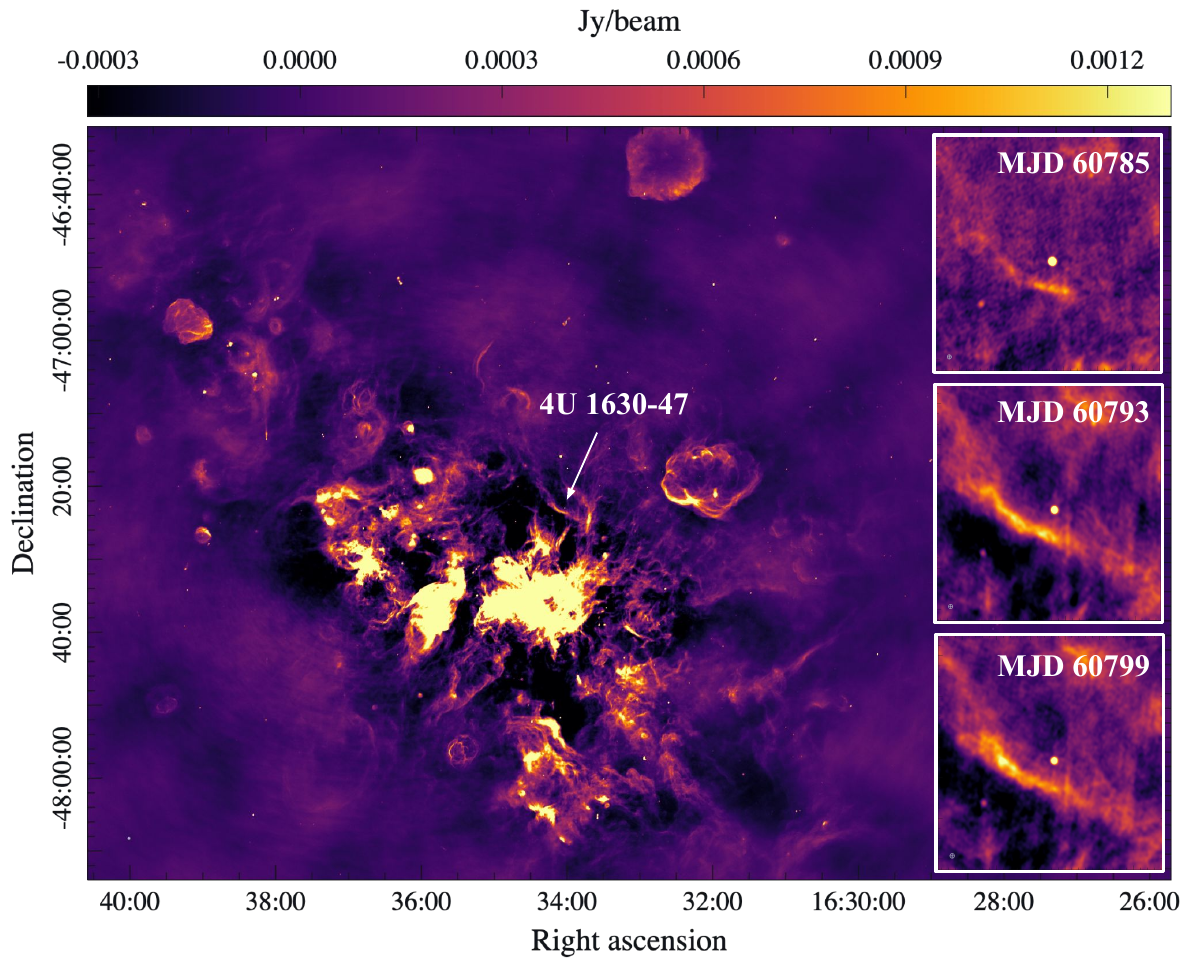}
    \caption{MeerKAT image of the sky field ($\sim$ 1.5 deg$^2$) hosting 4U\,1630-47. The image was obtained stacking all the fifteen radio epochs, for a total of $\sim 3.75$ hrs of observation. On the right, the three single brightest epochs (15 min of observation each) zoomed in on the position of the target.}
    \label{fig:LargeField}
\end{figure*}

4U\,1630-47 is a recurrent transient BH candidate XRB system. Discovered in 1969 \citep{Giacconi1972}, it undergoes outbursts approximately every $\sim$ 600–690 days, although shorter recurrence times and variable outburst durations have been observed (\citealt{Kuulkers1997}). Its distance lies between 4.7 and 11.5 kpc \citep{Kalemci2018}, although recent estimates favour the larger distance \citep{Kalemci_2025}. 4U\,1630-47 is believed to be a moderately high inclination system ($ i \sim$ 65$^{\circ}$-70$^{\circ}$) considering the detections of X-ray dips but not eclipses (\citealt{Kuulkers1998_1630}, \citealt{Tomsick_1998}). A highly ionised disc wind was detected from this source (see e.g., \citealt{Kubota_2007}, \citealt{DiazTrigo2014}, \citealt{King_2014}, \citealt{Miller_2015}). 
\cite{Augusteijn2001} identified an infrared counterpart based on observations taken during the 1998 outburst, suggesting that the system could contain a relatively early-type companion. Radio emission from 4U\,1630-47 was first detected by \cite{Hjellming1999} using the Very Large Array (VLA) and Australia Telescope Compact Array (ATCA). 
Despite the recurrence of the outbursts, the radio emission is usually faint, with flux densities not exceeding $\sim$ 5 mJy (at 1.3 GHz), which is consistent with the fact that this source often lacks bright hard states \citep{Capitanio_2015}. \cite{Zhang_2026} report the X-ray and radio emission from the latest outbursts, spanning 2020–2024. While the X-ray light curves show different morphologies but comparable flux levels, the radio emission fades more rapidly than the X-rays, and during the 2022–2024 outburst, no radio emission was detected. 

We present in this paper the results from the recent, quasi-simultaneous X-ray/radio observing campaign of 4U\,1630-47, covering its latest outburst, which occurred between April and July 2025. In this work we report the highest radio flux density observed to date from this source, occurred a few days after a rarely observed hard X-ray spectral state \citep{Delsanto25}. 

\section{Observations and data reduction}
\label{Sec:Obs}

\subsection{Radio data}

\begin{table}[ht!]
    \centering
    \caption{Radio flux densities and spectral indexes through the outburst.}
    \begin{tabular}{ccc}
    \midrule
    \midrule
    Time [MJD] & Flux density$_{\text{1.3GHz}}$ [mJy] & $\alpha$\\
    \midrule
    60777.132$\pm$0.004 & 0.71$\pm$0.14 &  -\\
    60785.992$\pm$0.004 & 26.45$\pm$0.10 & -0.31$\pm$0.04\\
    60793.089$\pm$0.004 & 10.37$\pm$0.18 & -0.21$\pm$0.11 \\
    60799.058$\pm$0.004 & 6.14$\pm$0.11 & -0.84$\pm$0.17 \\
    60806.027$\pm$0.004 & 4.00$\pm$0.17 & 0.17$\pm$0.35\\
    60817.938$\pm$0.004 & 1.81$\pm$0.19 & -1.94$\pm$0.67\\
    60826.933$\pm$0.004 & 1.37$\pm$0.15 & 0.11$\pm$0.69 \\
    60835.953$\pm$0.004 & 1.01$\pm$0.15 & 0.37$\pm$1.26 \\
    60841.840$\pm$0.004 & 0.84$\pm$0.13 & 0.40$\pm$1.06 \\
    60848.832$\pm$0.004 & 0.54$\pm$0.09 & - \\
    60855.812$\pm$0.004 & 0.32$\pm$0.11 & - \\
    60862.739$\pm$0.004 & 0.21$\pm$0.11 & - \\
    60867.718$\pm$0.004 & <0.31 & - \\
    60874.762$\pm$0.004 & <0.32 & - \\
    60883.833$\pm$0.004 & <0.21 & - \\
    \midrule
    \end{tabular}
    \label{tab:radio_lightcurve}
\end{table}

4U\,1630-47 (J2000 RA = 16$^{h}$34$^{m}$01.610$^{s}$, DEC = -47$^{\circ}$23$^{'}$34.80$^{''}$) was observed with the MeerKAT radio interferometer from MJD 60777 to MJD 60883 as part of the X-KAT programme (PI: Fender) for a total of fifteen epochs. The X-KAT programme aims at the radio follow-up of active XRB transients with the telescope MeerKAT. Data were acquired in the L-band, at a central frequency of 1.284 GHz and with a bandwidth of 0.85 GHz. The correlator was set up to provide 32768 channels with an 8-second mean integration time per visibility point. 4U\,1630-47 was observed for a total of 15 minutes per each observation; the primary calibrator (flux and bandpass) J1939-6342 was observed for 10 minutes, while the nearby secondary (phase) calibrator J1726-5529 was observed for 4 minutes (2 min per scan), immediately before and after the target observation. The polarisation calibrator, J1331+3030, was observed for 10 minutes. The minimum number of antennas used in the observations was 51 of the 64 available dishes, and the maximum baseline reached was 7.698 km.

We analyzed the observations using \texttt{OxKAT}\footnote{\url{https://github.com/IanHeywood/oxkat}} \citep{Heywood2020}, a Python-based pipeline designed for the semi-automatic processing of MeerKAT data. 
The workflow of \texttt{OxKAT} is as follows: it averages the measurement sets down to 1024 channels, then flags all fields (target and calibrators) using the \texttt{CASA} software \citep{CASAteam2022}. The first round of flagging consists of removing the edges of the frequency bandpass, known bad frequency channels and zero amplitude visibilities. A second round targets radio frequency interference (RFI) in the time and frequency domains of the calibrators, prior to deriving the flux and bandpass calibrations from the primary calibrator and the delay and complex gain calibrations from the secondary. These corrections are applied to the target field, whose data are then averaged in frequency (eight channels) and split to obtain a measurement set including only the target. Using the \texttt{TRICOLOUR}\footnote{\url{https://github.com/ska-sa/tricolour/}} package, specifically designed for RFI mitigation in MeerKAT data, another round of flagging is applied to the target measurement set. Finally, a first image of the target field is obtained using \texttt{WSClean} \citep{Offringa2014}. This image serves to generate an initial deconvolution mask, which is then applied in a second round of imaging after self-calibrating the data using \texttt{CUBICAL} \citep{Kenyon2018} to solve for phase and delay corrections. To avoid contamination from extended emission closer to the target, in the last run of imaging we also applied an inner-tukey-taper\footnote{for details, see \url{https://wsclean.readthedocs.io/en/latest/tapering.html}} of 5000 $\lambda$.
We used the final products by \texttt{OxKAT} to derive the Stokes-$I$ flux densities of the target and the in-band spectral properties averaged in eight channels for a good enough signal-to-noise (S/N) ratio. 
All the fifteen measurement sets from all the observation epochs were calibrated and imaged individually following the \texttt{OxKAT} workflow. We also produced a deep-field image stacking all the fifteen measurement sets. We used the task \texttt{concat} in \texttt{CASA} and then self-calibrated again and imaged the total of 15 obs $\times$ 15 min = 3.75 hrs of observation. The stacked image is shown in the main panel of Fig. \ref{fig:LargeField}.

4U\,1630-47 was detected in 12 of 15 epochs of observations at a position of RA = 16$^{h}$34$^{m}$01.609$^{s}$, DEC = -47$^{\circ}$23$^{'}$35.5$^{''}$. 
We used the task \texttt{imfit} in \texttt{CASA} for flux density measurements. We fitted a two-dimensional Gaussian with a full width at half maximum (FWHM) corresponding to the beam width of each observation ($\sim 7^{''} \times 5^{''}$). When the flux density was below the threshold of 3$\sigma$ of the local average root mean square deviation (rms), we calculated an upper limit. An upper limit is defined as three times the rms noise calculated in a nearby source-free region of the sky. In this region, the rms was $\approx$ 150 $\mu$Jy beam$^{-1}$. We obtained in the same way the flux densities for each of the eight spectral channels to determine the in-band spectral index, fitting them with a power-law, $S_{\nu} \propto \nu^{\alpha}$, where $S_{\nu}$ is the specific emission at the central frequency of each channel. Unfortunately, it was not possible to determine the radio spectral index for the observations where the radio flux density was below $\sim$ 0.8 mJy, due to the limited S/N ratio in the individual channels. The results are reported in Table \ref{tab:radio_lightcurve}, while the radio light curve and the radio spectral index evolution are reported in the first panels of Fig. \ref{fig:LC_X_radio} and compared with the X-ray light curve and hardness-ratio obtained from the Swift data (XRT and BAT). 

\subsection{X-ray data} \label{sec:Xray_data}

\begin{table} 
  \begin{center}
    \caption{List of the XRT observations of the source used in this work.}
    \begin{tabular}{c c c c}
    \hline
    \hline
    \textbf{ObsID} & {\bf Date} & \textbf{Obs. Mode} & \textbf{Flux} \\
    &  (MJD)$^\dagger$ &     & (erg $\rm cm^{-2}$ $\rm s^{-1}$) \\
     \hline
     *52 &  60777.33 & WT & $(1.50^{+0.07}_{-0.05}) \times 10^{-9}$ \\
     *58 &  60785.86 & WT & $(1.63^{+0.03}_{-0.02}) \times 10^{-8}$ \\
     *63 &  60791.65 & WT & $(1.53^{+0.06}_{-0.02}) \times 10^{-8}$  \\ 
     *65 &  60798.79 & WT & $(7.5 \pm 0.2) \times 10^{-9}$ \\
     *74 &  60806.65 & WT & $(3.00 \pm 0.04) \times 10^{-9}$ \\
     *82 & 60818.15 & WT & $(2.61^{+0.40}_{-0.30}) \times 10^{-10}$ \\
     *90 &  60827.06 & PC & $(7.0 \pm 0.6) \times 10^{-11}$ \\
     *94 &  60860.63 & PC & [$4.0 \times 10^{-12}$] \\ 
     *95 &  60862.18 & PC & [$4.3 \times 10^{-12}$ ]\\

     \hline
     \end{tabular}
     \tablefoot{*=00010910. $^\dagger$: it refers to the start of the observation. Flux values reported in square brackets correspond to upper limits, since the source is not detected by Swift/XRT.}
     \label{tab:xrt-obst}
  \end{center}
\end{table}

Since the beginning of the 2025 outburst, we activated a \textit{Swift}/XRT monitoring campaign starting from MJD 60771 until MJD 60897. 
We extracted the total XRT light curves in the energy bands 3-6 keV\footnote{The choice of 3 keV as the lower bound of the hardness-ratio band was motivated by the strong absorption affecting 4U\,1630-47 at energies below $\sim3$ keV.} and 6-10 keV, and the corresponding hardness-ratio, making use of the XRT product generator developed at the University of Leicester (\citealt{Evans_2007, Evans_2009}).

For the flux estimation, we only processed the OBSIDs quasi-simultaneous with the MeerKAT data (Table \ref{tab:xrt-obst}).
We used the standard tool \texttt{xrtpipeline} provided in \textit{HEASoft} (version 6.32.1), applying the most recent calibration files. Since no pile-up was present in the observations, the source spectra were extracted  from a circular region with a radius of 47 arcseconds centred on the target. The background was estimated from a nearby source-free region of the same size.

The 1–10 keV unabsorbed fluxes reported in Table~\ref{tab:xrt-obst} were obtained by fitting the spectra with the X-ray spectral fitting package \textsc{XSPEC} (version 12.13.1).
For the intermediate states, the spectra were modelled using a combination of a multicolour disc blackbody component (\texttt{diskbb}) and a thermal Comptonisation component (\texttt{nthComp}). Interstellar absorption was accounted for using the \texttt{TBabs} model, adopting the elemental abundances of \cite{Wilms2000} (\texttt{abund wilm}) and the photoelectric cross-sections from \cite{Verner1996} (\texttt{xsect vern}). For the hard states, the spectra were instead fitted using only the Comptonisation component.

To estimate the unabsorbed flux in the 1-10 keV band, we used the convolution model \texttt{cflux}, from which we also derived the corresponding uncertainties at the 68\% confidence level. For two observations, we could not derive the X-ray flux since the source was not detected by XRT. Therefore, we used the tool \texttt{XIMAGE/SOSTA} to estimate the $3\sigma$ upper limits at the source position in the PC mode pointings.

The \textit{Swift}-BAT survey data were obtained from the HEASARC public archive and analysed with the BAT-IMAGER software \citep{segreto10}. This software is optimized for the analysis of coded-mask telescope observations and reconstructs all-sky images by modeling the instrumental and sky background and subtracting it from the data. From these images it is then possible to extract light curves and spectra for any detected source.
For 4U\,1630-47 during its 2025 outburst, we extracted three light curves in the energy ranges 15–30 keV, 30-50 keV and 50-100 keV with a time binning of 1 day (fourth panel of Fig. \ref{fig:LC_X_radio}).

We also performed a broad-band spectral analysis using quasi-simultaneous XRT+BAT spectra. The averaged BAT spectra were extracted in twenty channels from 15 to 150 keV with the BAT IMAGER software \citep{segreto10} over seven time intervals that included the corresponding XRT observing times (see Tab. \ref{tab:broadband}). The time intervals were selected based on the BAT flux and hardness ratio as follows: 4 days for the first three spectra, 6 days for the following two, and 8 days for the last two.
We modelled the broad-band spectra with \texttt{TBabs*(diskbb+nthComp)}. We found that the thermal component was not required in the first and the last two spectra, consistent with the source being in a pure hard state.


\section{Results}\label{Sec:results}

\begin{figure}[ht!]
    \centering
    \includegraphics[width=\columnwidth]{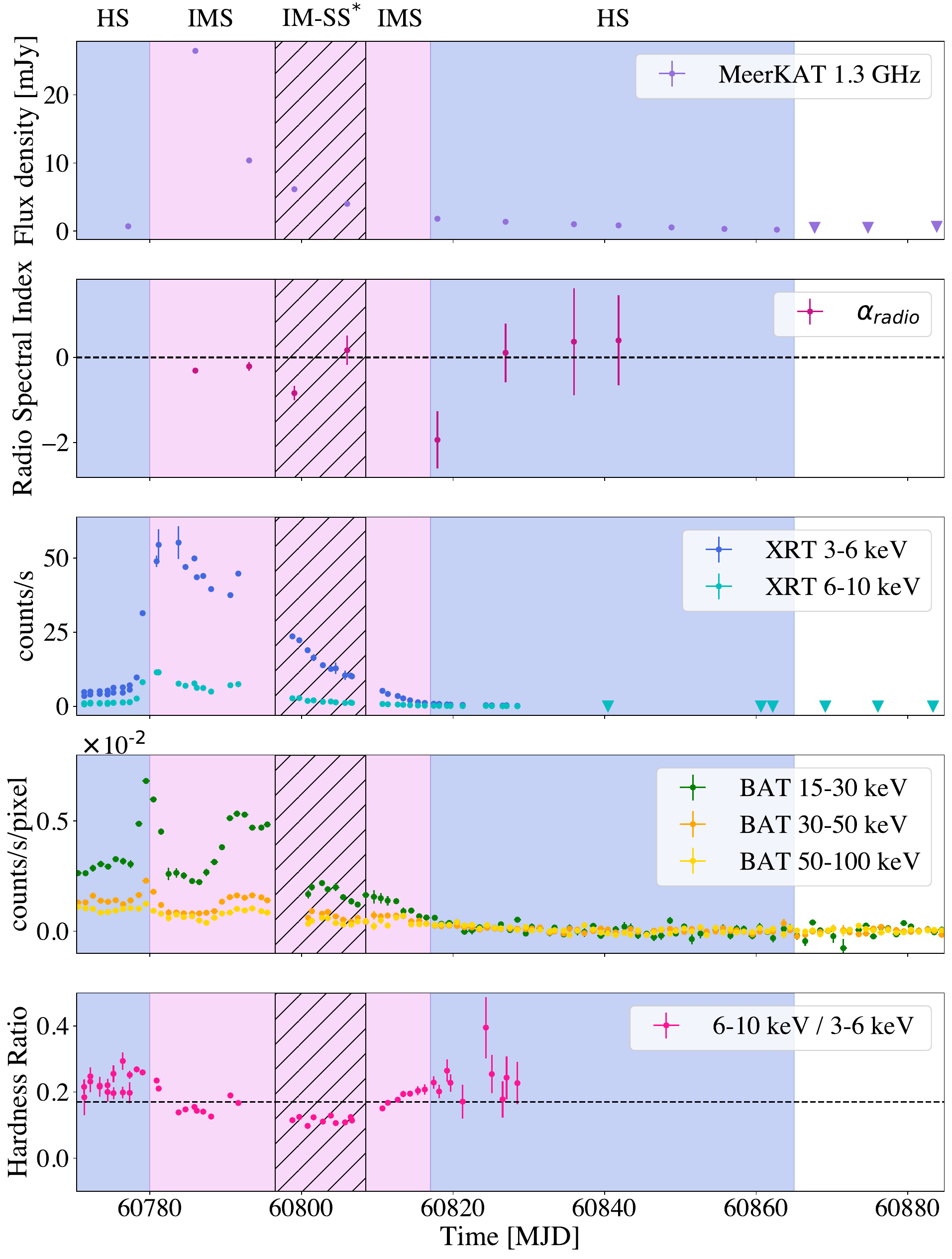}
    \caption{Radio and X-ray light curves and evolution of the multi-band spectral properties. First two panels from the top represent the evolution of the radio flux density and in-band spectral index, respectively. Upper-limits are shown as triangles. For clarity, we draw a dashed line corresponding to $\alpha = 0$ in the second panel. The third and fourth panels show the evolution of the X-ray light curve in the two XRT and three BAT spectral bands. The hardness ratio obtained dividing the count ratios of the two XRT bands is shown in the fifth panel. Here we draw a dashed line corresponding to HR $\sim$ 0.17, to facilitate visual comparison between harder and softer hardness-ratios. The shaded blue regions identify the hard state, the pink region the intermediate state, and the white region corresponds to the phase when the source dropped below detectability. We draw transverse lines to identify the intermediate-soft$^{*}$ phase.}
    \label{fig:LC_X_radio}
\end{figure}

\begin{figure}[ht!]
    \centering
    \includegraphics[width=\columnwidth]{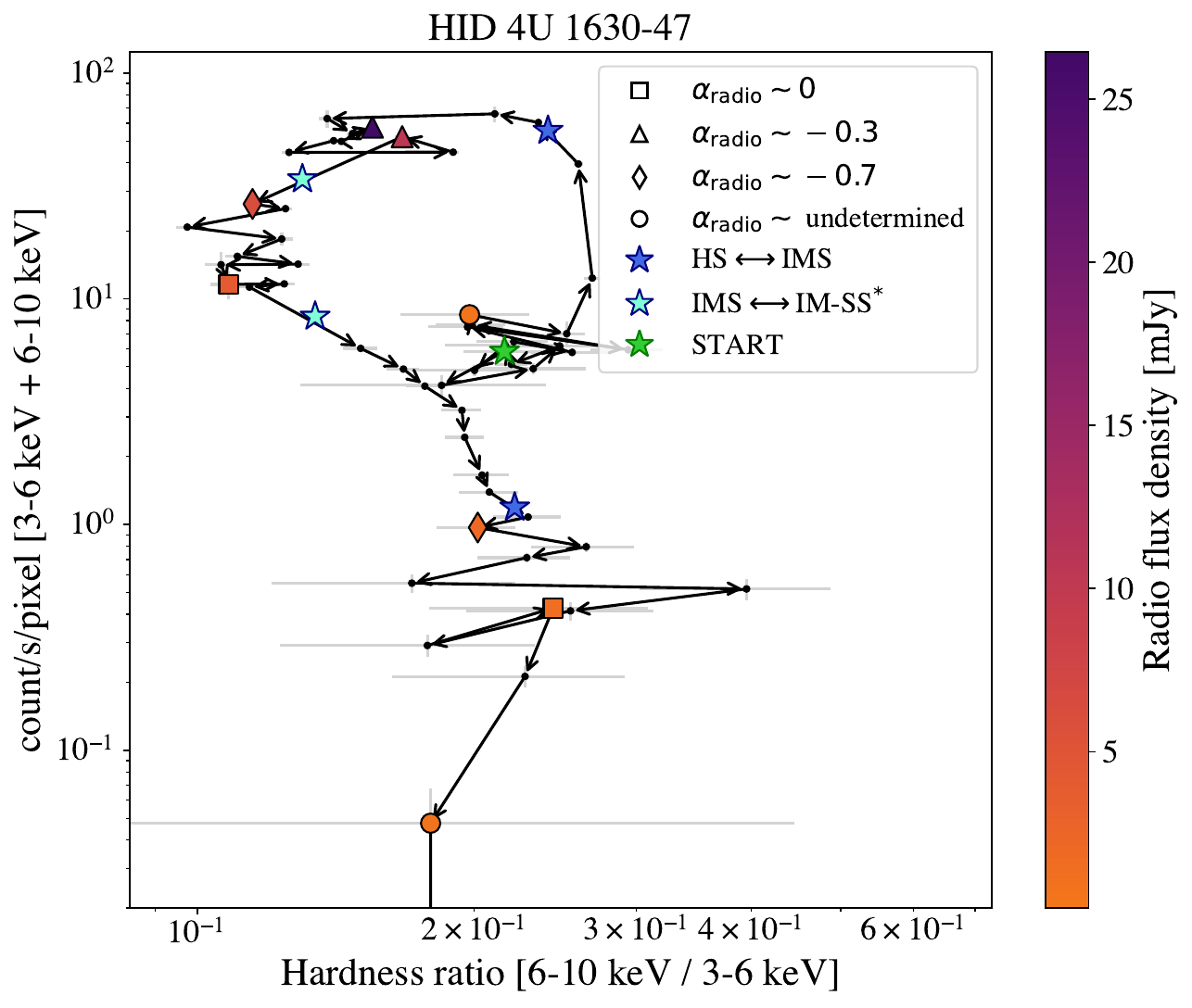}
    \caption{Evolution of the HID through the outburst, obtained using the XRT data. The chronological evolution is indicated by the arrows connecting the data points. Given the crowding of the points at the beginning of the outburst, the starting point is marked with a green star. State transitions are indicated by blue and cyan coloured stars. The coloured points correspond to the radio flux density as it is encoded by the colourbar on the right. Different markers are used to indicate the radio spectral properties: squares denote flat spectra, triangles slightly steep spectra, and diamonds steep spectra. Circles indicate observations for which the radio spectral index could not be determined.}
    \label{fig:HID}
\end{figure}

We report here on the evolution of the 2025 outburst of the black hole candidate XRB 4U\,1630-47, during which we recorded the brightest radio flux density observed to date from this source. To provide a comprehensive view of the outburst evolution from both the radio and X-ray perspectives, we present in Fig.\ref{fig:LC_X_radio} the radio (first panel) and X-ray light curves (XRT: third panel; BAT: fourth panel). The evolution of the radio in-band spectral index and the X-ray hardness ratio are shown in the second and fifth panel of Fig.\ref{fig:LC_X_radio}, respectively. In Fig.~\ref{fig:HID} we show the HID derived from the \textit{Swift} data: here the radio flux densities from MeerKAT are encoded by the colour scale, while spectral information in the radio band is indicated by different markers.

\begin{table*}
\begin{center}
\caption{Broad-band X-ray spectral parameters derived from \textit{Swift} (XRT+BAT) observations performed during the radio observations.}
\begin{tabular}{c c c c c c c}
\hline
\hline
 Observation & N$_H$ & $kT_{\rm in}$  & $\Gamma$ & $kT_{\rm e}$ & $F_{\rm unabs,1-100 keV}$ &$\chi^2_\nu$ \T\B\\ 
 \hline
 &  ($\times$10$^{22}$ cm$^{-2}$) & (keV) &  & (keV)  &   ($\times 10^{-9}$ erg cm$^{-2}$ s$^{-1} $) & (d.o.f.) \T\B\\
\hline
*52 &  12.3$\pm 0.9$ & $-$ & $1.97 \pm 0.08$ & $35^{+31}_{-10}$ & 4 & 1.23(160) \T\B\\
*58 &  $13.6 \pm 0.4$ & $1.3\pm{0.1}$ & $2.14 \pm 0.07$ & >10 &  29 & 1.01(640) \T\B\\
*63 & $12.3\pm 0.5 $  & $1.2^{+0.2}_{-0.5}$ & $2.33^{+0.06}_{-0.09}$ & >49 &  27  &   1.04(584) \T\B\\
*65 & 11.5$\pm$0.4 & $1.18\pm 0.08$ & $2.0 \pm 0.2$ & >10  & 12 &  1.06(562) \T\B\\
*74 & $11.5\pm0.8$ & 0.8$\pm$0.1 & 2.1$\pm$0.1 & >40 & 7 & 1.12(415) \T\B\\
*82 &$10^{+2}_{-1}$ & $-$  & 1.5$\pm$0.1 & >25 & 1 & 1.03(64)\T\B \\

*90 & $9\pm6$ &  $-$& 1.4$\pm0.3$ & >15 & 0.5 & 0.80(23)\T\B \\

\hline
\end{tabular}
\tablefoot{Spectra were fitted with the XSPEC model \texttt{TBabs*(diskbb+nthComp)}; for observations *52, *82, and *90, the disc component was not required by the data. Uncertainties are quoted at the 90\% confidence level. Observations are labeled for ObsID 00010910. Parameters without a component for that fit are marked by `$-$'.}
\label{tab:broadband}
\end{center}
\end{table*}

\subsection{Outburst evolution}

\subsubsection{Hard to intermediate state}
The outburst of 4U\,1630-47 started around MJD 60768: data taken with \textit{Swift} between MJD 60771-60772 shows that the source was in the hard state, which has been rarely observed in this source (ATel $\#$17139, \citealt{Delsanto25}). The outburst starts with a slow X-ray rise; around MJD 60779, the BAT counts peak. The XRT peak follows shortly after, at MJD 60781 and MJD 60784 respectively for the 6-10 keV and the 3-6 keV band. We tentatively identify the transition from the hard to the intermediate state shortly after the BAT peak, as indicated by the first blue star in Fig.~\ref{fig:HID}, following the chronological sequence marked by the arrows connecting the data points. 
At MJD 60784, we observe a decrease in the hardness ratio (HR) from  HR = $0.24\pm0.03$ to $0.138\pm0.003$. After the transition and the peak in the soft X-rays, we detect a large radio flare, with a peak flux density of $\sim$ 26 mJy. The corresponding radio spectral index is $\alpha = -0.31 \pm 0.04$: this slightly steep spectrum (triangles in the HID plot) may reflect a combination of self-absorbed synchrotron emission ($\alpha \sim 0$) at lower frequencies and optically thin synchrotron emission at higher frequencies ($\alpha \sim -0.7$). This spectral behaviour is consistent with the evolution observed during radio flares, when the contribution from optically thin emission can increase in association with the launch of mildly relativistic ejecta.

\begin{figure*}[ht!]
    \centering
    \includegraphics[width=0.86\linewidth]{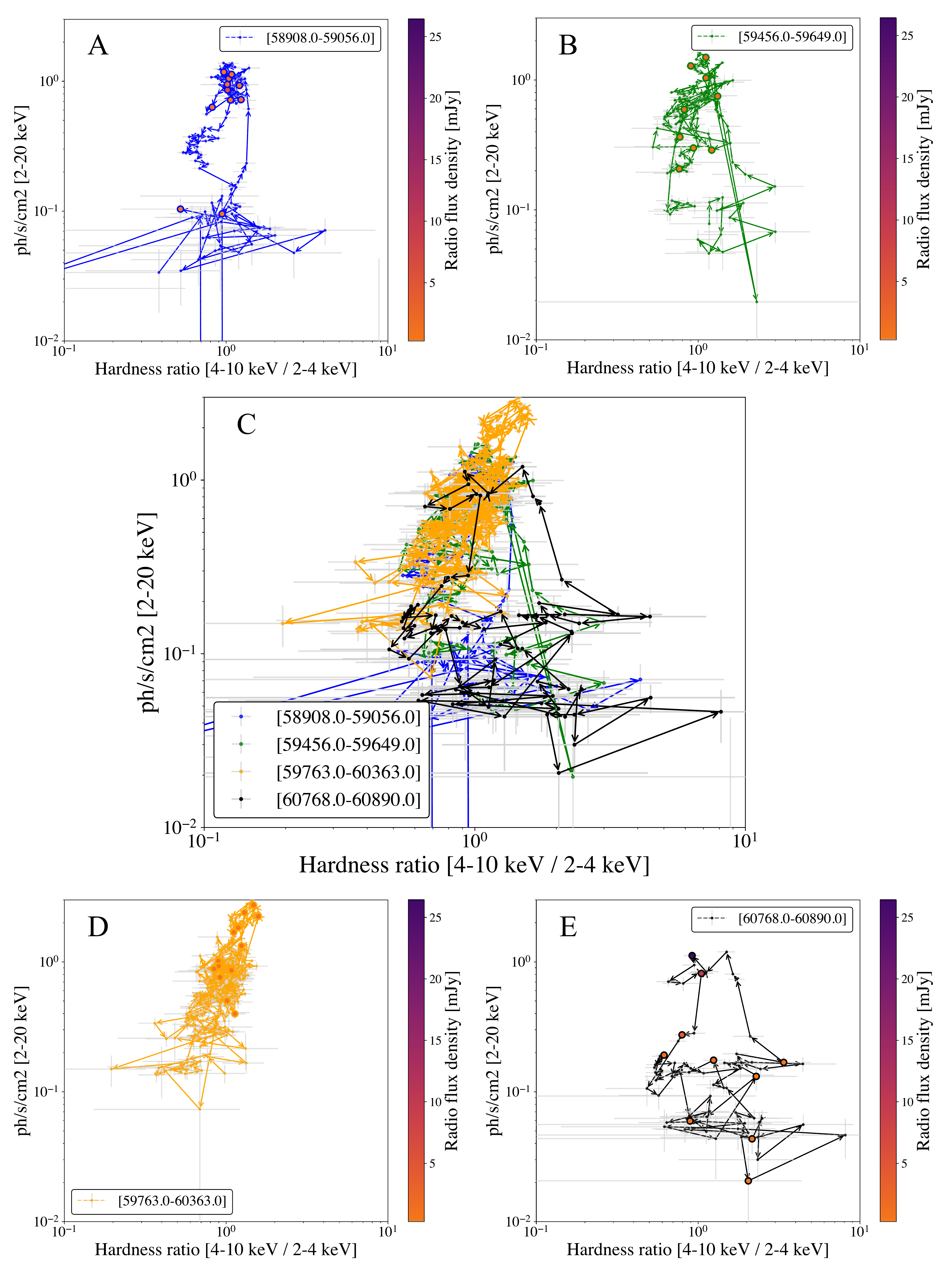}
    \caption{Comparison between the HIDs of the last four outburst of 4U\,1630-47 as observed by MAXI. The individual outbursts are shown in panels A, B, D, and E, where the colourbar is encoded with the MeerKAT radio flux densities. The HIDs are all over-plotted in panel C.}
    \label{fig:HID_maxi}
\end{figure*}

\subsubsection{Intermediate state} \label{sec:soft_state}
During the intermediate state, the X-rays exhibit a second peak; similarly to the first one, the hard X-rays (BAT) precede the soft X-rays (XRT). This second peak occurs when the source shows a brief re-hardening, with the HR increasing from $\sim 0.13$ to $\sim 0.17$. In the HID, a small loop can be clearly seen. Subsequently, the HR decreases again to values even lower than during the initial softening, reaching HR $\lesssim 0.12$.  
We note that, compared to previous outbursts, 4U\,1630-47 exhibits systematically harder X-ray spectra. This is evident in Fig.~\ref{fig:HID_maxi}, where we present the HIDs constructed from MAXI X-ray data\footnote{1-day-binned data, available at \url{https://maxi.riken}}. The 2025 outburst is presented in panel E, and compared in panel C with the previous events occurred between 2020 and 2024. Besides showing generally higher hardness values, especially during the initial phase of the outburst, the source spent significantly less time in the softer-state regions, which constitutes the most populated part of the HID during the previous outbursts of this source (and in outbursting BH-XRBs in general). This HID behaviour may be indicative of a failed outburst, during which the system does not transition into a stable soft state.

To further investigate the properties of this outburst, we attempted the Fourier analysis of the Swift/XRT data. Unfortunately, the resulting PDS were Poisson-noise-dominated, and did not show any significant feature, neither in the form of a quasi-periodic oscillation nor of broad-band noise. Hence, we could not use the timing information to improve the state classification, and we can only rely on the spectral information. We performed a broad-band spectral analysis with \textit{Swift} to derive information on the spectral states simultaneously with our radio observations. Our results are reported in Table \ref{tab:broadband}: the photon index $\Gamma$ increases as the source evolves towards softer spectral states. The electron temperature ($kT_e$) is constrained only in the first pure hard spectrum, while only a lower limit could be derived from the other six observations, since no high-energy cutoff is evident in these spectra. Together with the high disc temperature, this could be consistent with a soft spectral state interpretation for the observations XRT *58, *63, *65, *74. However, we note that the photon index never exceeds $\sim 2.3$ and, despite the high temperature of the inner disc ($kT_{\text{in}}$), this component is never dominant. This suggests that the source never reached a steady soft state that in this source is characterised by a thermal dominant disc component plus a faint, very steep power-law (see \citealt{Capitanio_2015}). We therefore infer that these observations are to be classified as  intermediate states.
 
Since the hard-intermediate and soft-intermediate states are difficult to disentangle based on spectral analysis alone, we cannot conclusively determine the exact behaviour of this peculiar outburst due to the lack of the timing information. However, considering both the broad-band spectra and the power density spectra reported by \cite{Capitanio_2015}, our intermediate-state observations appear more consistent with those classified by these authors as soft-intermediate states.  
We discuss this issue further in Section~\ref{sec:HID_harder}; throughout the paper, we refer to the interval characterised by the lowest HR during the 2025 outburst as intermediate-soft$^*$ state (IM-SS$^*$ in the plots). The reader should note that this notation is not intended to define a new accretion state, but rather to emphasise the uncertainty in the classification of this phase of the outburst.

As for the radio emission, following the bright flare the light curve shows a steady decay; the radio spectral index steepens after the source reaches the IM-SS$^*$ phase ($\alpha \sim -0.8$, diamonds in Fig.~\ref{fig:HID}), possibly indicating the quenching of the compact jet and the dominance of optically thin synchrotron emission from transient ejecta. The angular resolution of the MeerKAT observations is insufficient to resolve any potential transient ejecta, preventing us from confirming that the observed spectral index steepening arises from this component. Moreover, the following radio observation obtained during the intermediate-soft$^{*}$ state exhibits an unexpectedly flat spectrum (squares in Fig.~\ref{fig:HID}).

\subsubsection{Re-hardening and return to quiescence}
Starting at $\sim$ MJD 60810 the HR began to gradually increase again. We identify the intermediate state as the phase during which the HR increases (after the lower cyan star in the HID shown in Fig.~\ref{fig:HID}), and the hard state as the phase where the HR settles between $\sim 0.2$ and $0.3$ (following the lower blue star in the HID). We note that, after the return to the hard state, both the X-ray fluxes and radio flux densities have substantially decreased, resulting in larger uncertainties in both the HR and the radio spectral index. Nevertheless, $\alpha_{\text{radio}}$ is unexpectedly steep in the radio epoch shortly after the re-entry into the hard state. Afterwards, we continued to detect 4U\,1630-47 with MeerKAT until MJD 60862. For the epochs in which the spectral index could be measured, we find a flat radio spectrum, although the uncertainties are large enough that a steep spectrum cannot be ruled out. Unfortunately, the X-ray flux dropped to levels significantly below those observed at the beginning of the outburst around $\sim$ MJD 60840, as we became limited by the sensitivity of \textit{Swift}/XRT.

\subsection{The X-ray/Radio plane}\label{sec:radioXplane_results}

\begin{figure}[ht!]
    \centering
    \includegraphics[width=\columnwidth]{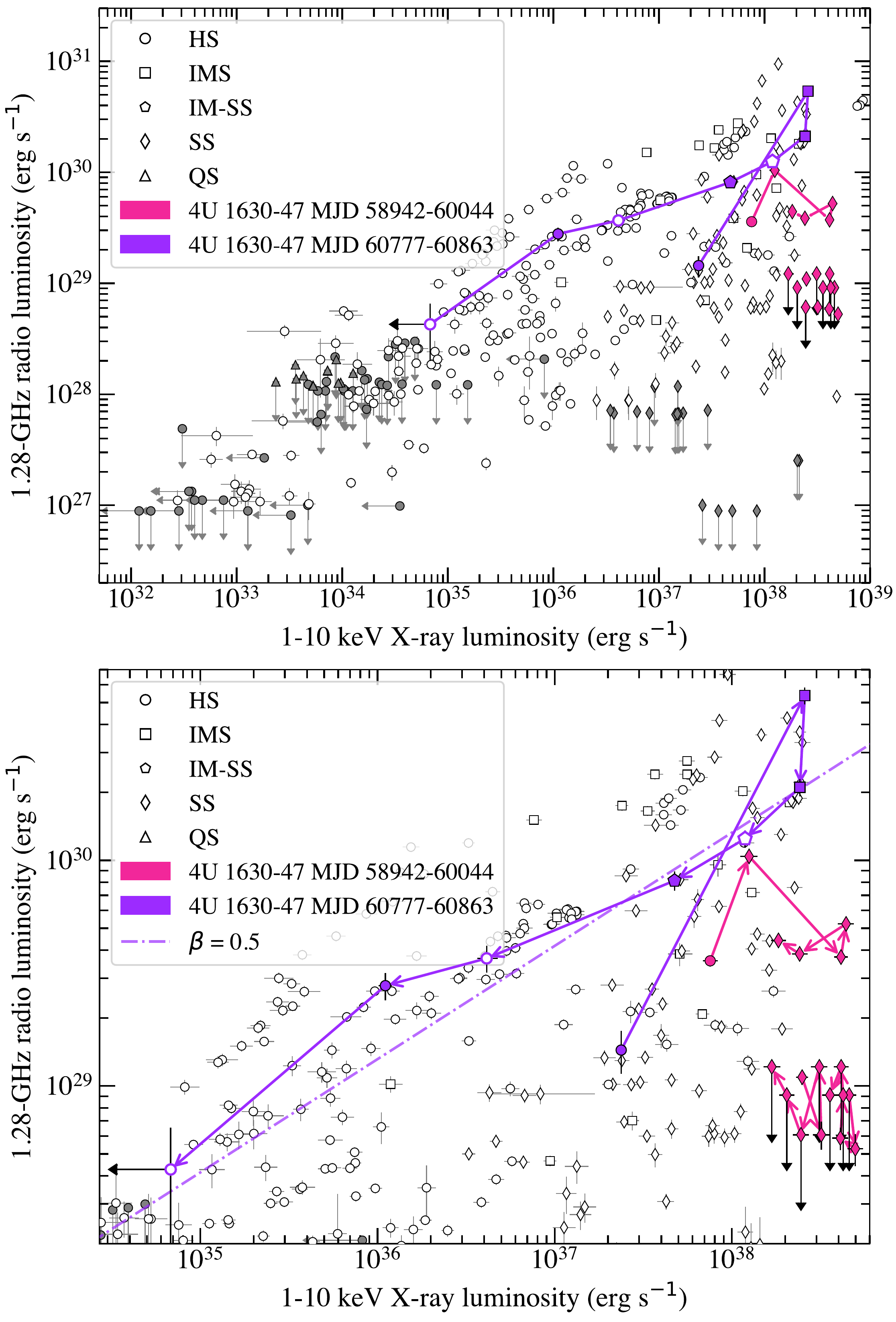}
    \caption{X-ray luminosity (Swift) vs. radio luminosity (MeerKAT) through the outburst. \textbf{Panel A:} Comparison between all the black-hole sources from \cite{Crook-Mansour_2026}. Detections are shown as hollow-markers, defined by the spectral states as stated in the legend, upper limits are coloured in gray. \textbf{Panel B:} Zoom-in on the source behaviour onto the plane. Violet markers (coloured and edged) present the data from the latest outburst, in magenta the ones from three other past outbursts. The dashed-dotted line corresponds to the fitted $L_{\text{radio}} \ \text{vs.} \ L_X$ relation to the coloured violet points, in which the radio spectrum is $\alpha_\text{radio} \gtrsim -0.3$.}
    \label{fig:LXvsLradio}
\end{figure}

We constructed the radio:X-ray luminosity plane converting the flux densities/fluxes measured into luminosities. We derived the luminosities for $11.5\pm0.5$ kpc, corresponding to the favoured estimate of \cite{Kalemci_2025}. This is also consistent with the choice of \cite{Crook-Mansour_2026}, from which we took the data corresponding to other outbursts of 4U\,1630-47 (occurred between MJD 58908-60890, see section~\ref{sec:HID} and Appendix~\ref{App:maxi_data}), as well as data from other sources observed with Swift and MeerKAT, as part of the SwiftKAT and ThunderKAT programmes, respectively\footnote{Website at \url{https://thunderkat.physics.ox.ac.uk/}}. The plane is presented in Panel A of Fig. \ref{fig:LXvsLradio}, while in Panel B we show a zoom-in on the source. 

We fitted the radio correlation considering only epochs with detections in both bands and a radio spectral index of $\alpha \gtrsim -0.3$ (coloured violet points in Fig.~\ref{fig:LXvsLradio}). This selection excludes epochs in which the radio spectral index could suggest the presence of unresolved transient ejecta, for which the radio correlation is not expected to hold. We also included the first radio epoch, for which the radio spectral index could not be measured, as the evolution of the outburst suggests that the radio emission at this epoch originated from a compact jet. We note that the time interval between the radio and X-ray measurements is within 24 hrs for all points in the plane except one, for which the radio observation was taken at MJD 60793.089, while the X-ray observation was taken starting at MJD 60791.65. Our selection also includes X-ray measurements classified as both hard and intermediate states. As discussed in section~\ref{sec:soft_state}, the X-ray spectral fits show that, even when a disc component was present, it never became dominant, with the Comptonised component still providing a substantial contribution. This suggests that these observations do not correspond to a fully disc-dominated state and supports their inclusion in the fit.

We obtain a slope $\beta = 0.50 \pm 0.02$, where $\beta$ is defined as $L_{\mathrm{radio}} \propto L_X^{\beta}$, that we show in Fig.~\ref{fig:LXvsLradio} as a dash-dotted violet line. The fit was performed in logarithmic space using a Markov Chain Monte Carlo approach to sample the posterior distribution of the $\beta$ parameter, of which we report the 1$\sigma$ uncertainty. Considering the full evolution of 4U\,1630-47 in this plane, it is possible that the source follows two distinct tracks: a steeper one at the beginning of the outburst and a shallower one towards the end, where it appears to reconnect with the standard track \citep{Gallo2003}. We discuss this in more detail in Section~\ref{sec:LxLr_discussion}.


\section{Discussion}\label{sec:discussion}

We have analysed the \textit{Swift} and MeerKAT data from the monitoring of the latest outburst of the candidate BH-XRB 4U\,1630-47, covering approximately three months. We present here the evolution of the outburst in terms of spectral properties in both the radio and X-ray bands, and we discuss the main differences with respect to previous outbursts.

\subsection{An unusual radio behaviour}\label{sec:radio_unusual}

The latest outburst of this candidate BH-XRB is clearly unusual: the observed radio flux density ($\sim$ 26 mJy) is almost an order of magnitude higher than previously reported, and for the first time we detect a flat radio spectrum, indicative of a compact jet. In \cite{Hjellming1999} the radio peaked at $\sim$ 2.6 mJy at 4.80 GHz, with the radio spectral index being $\lesssim -0.2$ through the whole outburst. Similarly in \cite{Zhang_2026}, the radio peak was $\sim 4-5$ mJy at 1.3 GHz in both the 2020 and 2021 outbursts, with an optically thin radio spectrum. When comparing the radio and X-ray light curves of past outbursts with the 2025 one, we find that the radio flux density typically shows an initial rise followed by a decay, whereas the X-ray emission is more complex, exhibiting multiple peaks. In contrast to previous outbursts, the latest one shows a radio spectral index spanning $-2 \lesssim \alpha \lesssim 0.4$. Its evolution suggests the presence of a compact jet (responsible for the flat radio spectrum) at both the early and late stages of the outburst, as well as a possible transient jet launched during the transition from the hard state to the intermediate state following the radio peak. In fact, during the radio peak and the epoch immediately following it, we detected a slightly steep spectrum ($\alpha \sim -0.3$), consistent with the jet evolving from optically thick to optically thin synchrotron emitting.

Later on, the spectral index steepened ($\alpha \sim -0.8$), while the X-ray spectrum became softer. The relatively low radio spectral index observed during soft X-ray states in previous outbursts (down to $\alpha \sim -1.4$) was interpreted as evidence of a transient jet interacting with the surrounding interstellar-medium (ISM) \citep{Zhang_2026}. This scenario may also account for the spectral index variability seen in the intermediate and late phases of the present outburst, particularly when considered alongside the radio spectral evolution and the HID behaviour (see subsection \ref{sec:HIDradio} below). After the return to the hard state, we measure spectral indices consistent with $\alpha \sim 0$, indicative of the re-establishment of a compact jet, possibly after being shortly quenched during the transition.

\subsection{The HID pattern} \label{sec:HID}

\subsubsection{A harder X-ray outburst} \label{sec:HID_harder}
The HID in Fig.~\ref{fig:HID} clearly indicates that the source traces a q-shaped track during the outburst. The transition to softer states occurs between MJD 60781 and MJD 60810. 
Nevertheless, this latest outburst exhibits a harder X-ray hardness ratio than previous ones. This is evident from the HIDs in Fig.~\ref{fig:HID_maxi}, obtained using MAXI data\footnote{Details of the MAXI data selection are provided in Appendix \ref{App:maxi_data}.}. The three previous outbursts spent a longer time in the soft state, whereas in 2025 the source remained only briefly in the softer region of the diagram before rapidly returning to the hard branch. 

The 2025 outburst also differs from previous ones in its duration and light curve morphology. Past outbursts display more pronounced secondary peaks evolving over longer timescales than the two closely spaced peaks of the latest event (see Fig.\ref{fig:maxi_lc} in Appendix \ref{App:maxi_data}). This results in the HIDs of the three previous outbursts (panels A, B, D of Fig.~\ref{fig:HID_maxi}) being more populated than that of the latest one (panel E of Fig.\ref{fig:HID_maxi}), particularly for the 2022–2024 event (MJD 59763–60363). 
We note that the 2022-2024 outburst exhibits exceptionally bright peaks, occurring during the hard-to-soft transition, based on the position they cover in the HID. It is possible that the source entered a super-luminous X-ray state, a phenomenon observed in only a handful of sources (e.g., \citealt{Motta_2012}, \citealt{Uttley_2015}). The peak emission of the 2025 outburst is slightly lower, but comparable to, those reached during the outbursts started in $\sim$ 2020 (MJD 58908-59056) and 2021 (MJD 59456-59649). 

All these characteristics contribute to highlight the peculiarity of the 2025 outburst, both for what concerns the radio and the X-ray emission, as already discussed in \ref{sec:radio_unusual}. The comparison between the HIDs in Fig. \ref{fig:HID_maxi} indicates that the 2025 event was likely a failed outburst. Only information from the timing analysis could conclusively confirm the failed  nature of the outburst, but, unfortunately, the available data did not allow us to perform such an investigation. We note that \cite{Zhu_2026} carried out the timing of the source using NICER data; unfortunately, QPOs were detected, but in a phase preceding the transition from the hard to the intermediate state (MJD $\lesssim$ 60780), hence their results do not help our state classification. Nevertheless, the broad-band spectral analysis indicates that the 2025 outburst likely did not reach a stable soft state. Rather, the source appears to have stopped in an intermediate state. The behaviour of 4U\,1630-47 during this outburst is reminiscent of its 2010 outburst. In \cite{Capitanio_2015}, a comparison between the 2006/2008 and 2010 outbursts revealed that the latter exhibited harder X-ray spectra than the former, with $\Gamma$ remaining around 2. However, unlike in the 2010 outburst, in the 2025 event 4U\,1630-47 clearly exhibited a canonical hard state, as inferred from the evolution of the broad-band spectra.

\subsubsection{Radio evolution across the HID} \label{sec:HIDradio}

The relatively bright flare detected during the latest outburst of 4U\,1630-47 has enabled, for the first time,  the detection of both the compact and transient jets throughout the outburst.
During the first transition from the hard to the intermediate state we infer that the radio emission likely includes contributions from both a compact jet and unresolved transient ejecta. The presence of transient ejecta is expected at this stage of the outburst and is typically observed following a flaring episode (see e.g., \citealt{Fender2004}, \citealt{Fender2009}). During the soft X-ray state, the compact jet is typically quenched, and radio detections generally show steep spectra. In some cases, one or both of the approaching and receding jets launched after flaring episodes can be resolved as they propagate away from the binary system (see e.g., \citealt{Corbel2002}, \citealt{Gallo_2004}, \citealt{Bright2020}, \citealt{Carotenuto_2021}, \citealt{Hughes_2025b}). For 4U\,1630-47 we did not  directly resolve the transient jets, as the system lies at a relatively large distance ($\sim$ 11 kpc) and the MeerKAT angular resolution was insufficient to disentangle any discrete ejecta from the core. Using the information provided by the radio spectral properties, we were able to infer the presence of the compact jet for the first time ever in this source. We interpret the spectral steepening observed from the onset of the radio flare (MJD 60785) as suggestive of the launch of transient jet ejecta, which remain unresolved in our radio images. The lack of spatially resolved ejecta, however, prevents us from confirming this interpretation. We cannot exclude the possibility that the spectral steepening instead reflects a shift in the spectral break of the compact-jet spectrum associated with its progressive quenching. Nevertheless, the unusually high radio flux densities and the overall evolution of the radio spectral index favour a scenario in which discrete ejecta were launched and propagated away from the binary. 

The interpretation of the radio spectral indices at the epochs corresponding to MJD 60806 and MJD 60817 is more challenging than for the other observations. On MJD 60806, we measure a slightly inverted spectrum with $\alpha_{\mathrm{radio}} \sim 0.2$, suggesting the presence of a compact jet; however, based on the X-ray properties and the outburst phase, we would expect the compact jet to still be quenched at this epoch, i.e. $\alpha_{\mathrm{radio}} \sim -0.7$. At MJD 60817, the situation is reversed: $\alpha_{\mathrm{radio}}$ is extremely steep, while the X-ray emission is that typical of the hard state; thus, a flat radio spectrum ($\alpha_{\mathrm{radio}} \sim 0$) would be expected, if only a core jet was present. Looking at the symbols used in Fig.~\ref{fig:HID}, and following the counterclockwise direction of the HID evolution, triangles ($\alpha_{\mathrm{radio}} \sim -0.3$) are expected between the first blue and cyan stars, diamonds ($\alpha_{\mathrm{radio}} \sim -0.7$) are expected between the two cyan stars, and squares ($\alpha_{\mathrm{radio}} \sim 0$) are expected before and after the blue stars. The fifth and sixth radio epochs (MJD 60806 and 60817, respectively) are clear exceptions to this. 

There are two possible explanations for the observed behaviour: (i) the compact jet is never quenched, as the source never enters the soft state. 
The steep radio spectra measured at MJD 60799 and 60817 are due to transient ejecta launched approximately at the time of the radio flare, now interacting with the surrounding ISM and producing re-brightening; they therefore dominate the radio spectrum over the compact jet component. A second possibility is that (ii) the compact jet is quenched at MJD 60799, but reappears very soon and earlier than what would be expected in an ordinary outburst, when the hardness ratio is still relatively low and the source still in the intermediate state (MJD 60806). At MJD 60817, the transient ejecta, having faded and gone undetected in the radio at MJD 60826, interact with the ISM, re-brighten, and dominate the emission over the compact jet. Particle acceleration associated with the jet–ISM interaction can explain the extremely low $\alpha_{\mathrm{radio}}$ measured at this epoch. Alternative explanations include (i) the launch of a second discrete ejection later during the outburst, or (ii) an intrinsic change in the properties of the compact jet. For the former, we note that the cadence of our radio observations does not allow us to constrain changes in the radio behaviour on timescales shorter than approximately one week. Nevertheless, given that the source was already substantially fainter in X-rays by this stage, a change in the accretion state that could trigger a new ejection appears unlikely. Similarly, the second possibility would require a rather drastic change in the radio properties of the compact jet, for which we find no evidence.

When comparing the radio emission across the HIDs associated with past outbursts in Fig.~\ref{fig:HID_maxi}, we note that most radio detections are clustered in the region of the diagram corresponding to the initial transition from the hard to the soft state. This is consistent with the detection of transient ejecta observed after their launch and likely interacting with the ISM, as suggested by their relatively low radio spectral indices \citep{Zhang_2026}. During the 2025 event, we directly detected the compact jet, and radio emission throughout the entire X-ray evolution of the outburst. The coupled X-ray and radio evolution clearly indicates that the 4U\,1630-47 2025 outburst was peculiar. This interpretation is further supported by the absence of a transition into a stable soft state and by the X-ray spectral analysis, which shows that the disc component never became fully dominant. Taken together, these characteristics may be consistent with a failed-outburst scenario (see sec. \ref{sec:HID_harder}).

\subsection{The L$_{\text{X}}$ vs. L$_{\text{Radio}}$ pattern} \label{sec:LxLr_discussion}

The pattern followed by 4U\,1630-47 in the radio:X-ray luminosity plane is intriguing. 
Unlike in previous outbursts, the source shows a clearer correlation and possibly a transition from the steep to the standard branch.
Similar behaviour has been observed in other sources; among the best monitored ones are H1743-322 \citep{Coriat2011}, MAXI\,J1348-630 \citep{Carotenuto_2021b}, and Swift\,J1727.8-1613 \citep{Hughes_2025b}, but other examples are Swift\,J1753.5-0127 \citep{Plotkin_2017}, XTE\,J1752-223 \citep{Ratti2012}, MAXI\,J1659-152 \citep{Jonker_2012}, MAXI\,J1535-571 (\citealt{Russell_2019}, \citealt{Parikh_2019}), GRS\,1739-278 \citep{Xie_2020}, and MAXI\,J1631-472 \citep{Monageng_2021}. The reader should note that the radio:X-ray luminosity correlation is formally defined using emission from the compact jet. Some authors exclude epochs potentially contaminated by transient ejecta, while others model the spectra and subtract the optically thin component (the latter possibly introducing additional uncertainty in the measurements, as it requires the introduction of a model). We adopted the first approach, excluding from the fit observations in which the radio spectral index could suggest the presence of unresolved transient ejecta. We then included all remaining radio measurements that were quasi-simultaneous with the Swift observations ($\Delta t < 2$ days). 

The origin of the two tracks in the $L_{\text{X}}$ vs. $L_{\text{radio}}$ correlation is still debated. Proposed explanations include differences in the radiative efficiency of the accretion disc \citep{Coriat2011}, variations in the jet magnetic field \citep{CasellaPeer2009}, the presence of an inner accretion disc \citep{Meyer-Hofmeister2014}, or relativistic beaming \citep{Motta_2018}. \cite{EspinasseFender_2018} also found a relation between the radio:X-ray correlation of black hole systems and the radio spectral index, with standard track sources exhibiting flatter spectra ($\alpha \sim 0.2$) compared to steep track systems ($\alpha \sim -0.3$). Interestingly, 4U\,1630-47, which lies on the steep branch during all previously monitored outbursts, exhibits a shallower $L_{\text{radio}}$ vs. $L_X$ correlation and flatter spectral indices in the latest event, reconnecting to the standard track towards the end.
 
This behaviour is unprecedented for this source, and suggests that the peculiar 2025 outburst may have triggered the production of a more powerful jet.
Optically thin synchrotron emission from past outbursts suggests that a compact jet was likely present and launched ejecta, but remained too faint to be detected. The short hard states typical of this source may be the reason why the compact jet was not detected in previous outbursts. While we cannot exclude a contribution from unresolved transient ejecta to the total flux density during the intermediate states, the trend observed in this plane, compared with previous outbursts, suggests that the compact-jet contribution was more prominent during the 2025 outburst, resulting in a shallower track. More in general, the particularly high radio flux densities observed throughout the outburst allowed us to track 4U\,1630-47 across a substantially broader range of luminosities in the radio:X-ray plane.

If we consider all our measurements in the diagram, we obtain a correlation of the form $L_{\text{radio}} \propto L_X^{\beta}$, with $\beta \sim 0.5$ (see section \ref{sec:radioXplane_results}). By eye, we can tentatively distinguish two different tracks followed by the source: a steeper one at the beginning of the outburst and a shallower one towards the end, with a possible transition between the two occurring around MJD 60793. Unfortunately, the small number of data points associated with the two tracks (particularly for the highly tentative steep track identified during the rising phase) prevents us from performing reliable fits to determine their respective power-law indices, as has been done, for example, for \textit{hybrid} sources such as MAXI\,J1348-630 \citep{Carotenuto_2021b}, Swift\,J1727.8-1613 \citep{Hughes_2025b}, and H1743-322 \citep{Coriat2011}. However, if such a transition occurred in 4U\,1630-47, there is an important difference compared to the other systems discussed above. In those systems, the steep and shallow tracks connect at a specific X-ray luminosity, whereas 4U\,1630-47 appears to begin the outburst on a steep track and transition to a shallower one approximately after the radio flare. The source then continues to follow the shallow track, while remaining at a relatively higher radio luminosity for a given X-ray luminosity than during the beginning of the outburst.

We also note that MAXI\,J1348-630 and Swift\,J1727.8-1613 span a broader range of luminosities and were more densely monitored. In \cite{Coriat2011}, different outbursts of the source H1743-322 were considered in constructing the radio:X-ray plane. Similarly to 4U\,1630-47, most of the measurements show H1743-322 following the steep track; however, during some outbursts it was possible to detect the source at very low X-ray luminosities, where it reconnects to the standard track.


\section{Summary and Conclusions}\label{sec: conclusions}

The 2025 outburst of the black hole candidate XRB 4U\,1630-47 has proven to be an exceptionally bright radio outburst for this source. In this paper, we reported on its evolution in both the radio and X-ray bands, using quasi-simultaneous MeerKAT and Swift observations. Using radio spectral information, we inferred, for the first time, the presence of the optically thick synchrotron-emitting compact jet at both the beginning and the end of the outburst, as well as optically thin synchrotron emission that we ascribed to unresolved transient ejecta launched during the radio flare. The jet evolution is generally consistent with the standard behaviour across X-ray states; the apparent exception at MJD 60817 can be interpreted in terms of jet–ISM interactions, which are plausible given the system’s location in a dense and crowded region of the Galactic disc. 

Compared to previous outbursts, the 2025 event exhibits relatively hard X-ray spectra throughout its entire evolution. Moreover, it has a shorter duration and the spectral analysis and hardness ratio indicate that only the hard and the intermediate states were sampled, while the soft state was only sampled for a short period of time (less than a few days), if at all. We therefore argue that the 2025 outburst of 4U\,1630-47 is likely a \textit{failed} outburst. This is also consistent with the shallow track followed by the source in the radio:X-ray plane, which differs from previous outbursts and resembles that of other XRB systems (e.g., H1743-322) during a failed outburst. 

We conclude that the exceptionally bright radio emission observed during the 2025 outburst may be linked to its nature as a failed outburst. If this is the case, the higher radio brightness of a system during a failed outburst may be the most obvious property - besides the different range of hardness ratios sampled - that differentiates a source in an ordinary outburst from a source in a failed outburst (\citealt{Capitanio2009}, \citealt{Motta2010a}). 
The coupled radio and X-ray properties suggest that this event exhibited different accretion–ejection behaviour compared to previous, ordinary outbursts, leading to enhanced jet emission while the accretion flow appears to be more radiatively inefficient. These results further highlight the importance of dense radio monitoring, particularly when combined with quasi-simultaneous X-ray observations, for probing the accretion–ejection coupling and constraining the nature of XRB outbursts. Similar multi-wavelength campaigns on future outbursts from other systems will be essential to determine whether the behaviour observed in 2025 represents a common feature of failed outbursts.


\begin{acknowledgements}
We thank the anonymous referee for the helpful comments and suggestions. IM and SEM acknowledge support from the INAF Fundamental Research Grant (2022) EJECTA.
MDS, AS and CS acknowledge ASI-INAF program I/004/11/6 (Swift). MDS acknowledges INAF Large Grant 2023 BLOSSOM O.F. 1.05.23.01.13.
CM acknowledges support from the Spanish MINECO program (PID2023-148661NB-I00).
RF acknowledges support from the UKRI, European Research Council Synergy Grant 'Blackholistic' (grant agreement number 101071643) and The Hintze Family Charitable Foundation. AM acknowledges support from the Fund Vera Rubin/Chile 2024, under the project DIA 1736 "Silent black holes around red supergiants". MCB acknowledges support from the INAF Fundamental Research Grant XBOOM.

The MeerKAT telescope is operated by the South African Radio Astronomy Observatory, which is a facility of the National Research Foundation, an agency of the Department of Science and Innovation.

We acknowledge the use of the Ilifu cloud computing facility – www.ilifu.ac.za, a partnership between the University of Cape Town, the University of the Western Cape, Stellenbosch University, Sol Plaatje University, and the Cape Peninsula University of Technology. The Ilifu facility is supported by contributions from the Inter-University Institute for Data Intensive Astronomy (IDIA – a partnership between the University of Cape Town, the University of Pretoria and the University of the Western Cape), the Computational Biology division at UCT and the Data Intensive Research Initiative of South Africa (DIRISA).

\end{acknowledgements}

\section*{Data Availability}

Data from the Neil Gehrels Swift Observatory are publicly available from HEASARC (https:
//heasarc.gsfc.nasa.gov/). The BAT-IMAGER software is proprietary, while the products are available upon request to the developer A. Segreto.

The un-calibrated MeerKAT visibility data presented in this paper are publicly available in the archive of the South African Radio Astronomy Observatory at https://archive.sarao.ac.za. The python source code used to perform the calculations is available upon reasonable request to the authors.

%
%

\bibliographystyle{aa.bst}
\bibliography{biblio} 

\newpage
\begin{appendix} 
\section{MAXI data selection} \label{App:maxi_data}

\begin{figure}[ht!]
    \centering
    \includegraphics[width=\columnwidth]{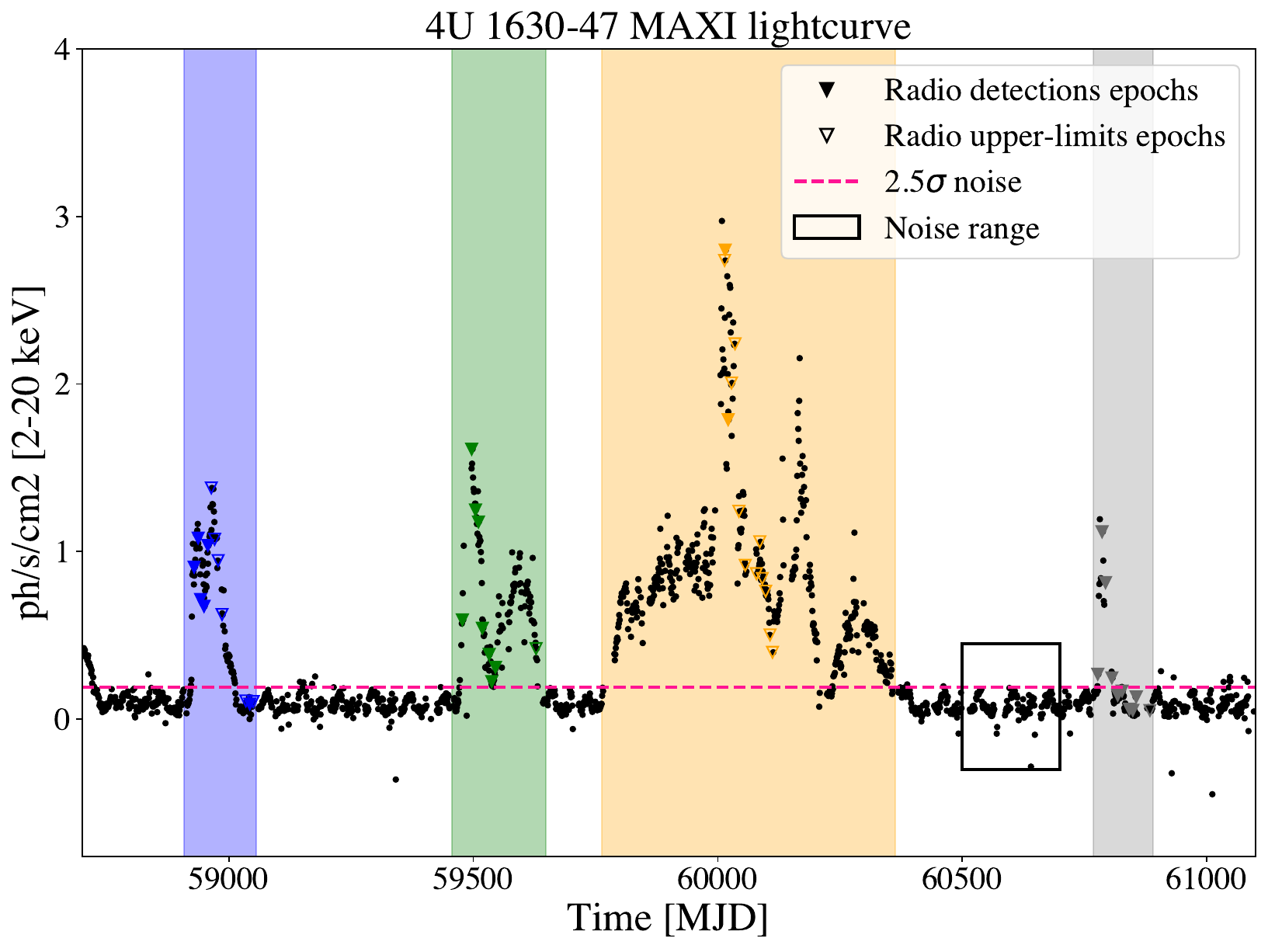}
    \caption{MAXI light curve of 4U\,1630-47 with the selection for the HID comparison data. We coloured the MJD ranges with the same colours used for the different HIDs in Fig.\ref{fig:HID_maxi}, i.e. blue: MJD $\in$ [58908-59056]; green: MJD $\in$ [59456-59469]; yellow: MJD $\in$ [59763-60363]; gray: MJD $\in$ [60768-60890]. Filled triangles are over-plotted where there is a radio detection, empty triangles in the case of a radio upper-limit.}
    \label{fig:maxi_lc}
\end{figure}

We selected the MAXI data from the latest outburst of 4U\,1630-47 as shown in Fig. \ref{fig:maxi_lc}. We coloured the ranges in MJDs with the same colours used for HIDs in Fig. \ref{fig:HID_maxi}. We pre-selected outburst data measuring the median of the noise flux: we chose an arbitrary range between the outbursts, corresponding to MJD 60500-60700 (black-contoured box in Fig. \ref{fig:maxi_lc}). Then we applied a mask flagging all the data below 2.5$\sigma$ of the noise. We re-defined our selection based on the epochs of the radio observations: since in the 2025 outburst radio detections extend tens of days beyond the X-ray flux returning to the noise level, we accordingly broadened the time range. We also extended the range of the other outbursts, including both the rise and decay phases of the X-ray emission, to ensure a more consistent comparison of the HIDs. For clarity, we report in Table \ref{tab:MJDs_maxi} the outbursts time ranges both in calendar and MJD dates. 

\begin{table}[ht!]
    \centering
    \caption{Time ranges of the MAXI data selection.}
    \begin{tabular}{cc}
    \midrule
    \midrule
    Time [MM/YYYY] & Time [MJD] \\
    \midrule
    02/2020-07/2020 &  58908-59056 \\
    08/2021-03/2022 &  59456-59649 \\
    07/2022-02/2024 &  59763-60363 \\
    04/2025-07/2025 &  60768-60890 \\
    \midrule 
    \end{tabular}
    \label{tab:MJDs_maxi}
\end{table}

\section{Radio spectra table}

\begin{table}[ht!]
    \centering
    \caption{Flux density of the six frequency channels used to measure the radio spectral index.}
    \rotatebox{90}{
    \begin{tabular}{c|cccccc}
    \midrule
    \midrule
     \diagbox{Time}{Frequency} & 1.02 GHz & 1.12 GHz & 1.23 GHz & 1.34 GHz & 1.44 GHz & 1.55 GHz  \\
    \midrule
    MJD 60785.992$\pm$0.004 & 29.1$\pm$0.5 mJy & 28.8$\pm$0.3 mJy & 28.7$\pm$0.2 mJy & 26.7$\pm$0.2 mJy & 26.8$\pm$0.5 mJy & 25.6$\pm$0.2 mJy \\
    MJD 60793.089$\pm$0.004 & 11.7$\pm$0.6 mJy & 11.5$\pm$0.5 mJy & 10.4$\pm$0.3 mJy & 11.0$\pm$0.3 mJy & 11.1$\pm$0.3 mJy & 10.5$\pm$0.3 mJy \\
    MJD 60799.058$\pm$0.004 & 7.8$\pm$0.6 mJy & 8.1$\pm$0.4 mJy & 7.7$\pm$0.3 mJy & 6.1$\pm$0.3 mJy & 6.2$\pm$0.3 mJy & 5.6$\pm$0.2 mJy \\
    MJD 60806.027$\pm$0.004 & 3.9$\pm$0.7 mJy & 3.9$\pm$0.5 mJy & 4.1$\pm$0.3 mJy & 4.1$\pm$0.3 mJy & 3.9$\pm$0.2 mJy & 4.3$\pm$0.2 mJy \\
    MJD 60817.938$\pm$0.004 & 3.5$\pm$0.6 mJy & 2.3$\pm$0.4 mJy & 2.0$\pm$0.4 mJy & 1.8$\pm$0.3 mJy & 1.5$\pm$0.3 mJy & 1.8$\pm$0.3 mJy \\
    MJD 60826.933$\pm$0.004 & 1.3$\pm$0.4 mJy & 1.3$\pm$0.4 mJy & 1.6$\pm$0.3 mJy & 1.6$\pm$0.3 mJy & 1.4$\pm$0.2 mJy & 1.3$\pm$0.2 mJy \\
    MJD 60835.953$\pm$0.004 & 0.8$\pm$0.7 mJy & 1.1$\pm$0.6 mJy & 1.4$\pm$0.4 mJy & 1.3$\pm$0.3 mJy & 1.0$\pm$0.3 mJy & 1.2$\pm$0.2 mJy \\
    MJD 60841.840$\pm$0.004 & 0.9$\pm$0.5 mJy & 0.4$\pm$0.3 mJy & 1.2$\pm$0.3 mJy & 1.1$\pm$0.3 mJy & 1.4$\pm$0.2 mJy & 0.5$\pm$0.2 mJy \\
    \midrule
    \end{tabular}}
    \label{tab:placeholder}
\end{table}

\end{appendix}

\end{document}